\documentclass[10pt,twocolumn,letterpaper]{article}
\usepackage{wacv}
\usepackage[T1]{fontenc}
\usepackage{booktabs}
\usepackage{amsmath}
\usepackage{graphicx}
\usepackage{iftex}
\ifPDFTeX
  \usepackage[accsupp]{axessibility}
\fi
\usepackage[pagebackref,breaklinks,colorlinks,allcolors=blue]{hyperref}
\def\wacvPaperID{8}
\def\confName{WACV}
\def\confYear{2027}

\title{What Sounds Are Actually There? Source-Level Counterfactual Evaluation for Audio-Visual Editing Inventories}

\author{HaeJun Yoo \qquad Myoung-Wan Koo \qquad Du-Seong Chang\\
Sogang University, Republic of Korea\\
{\tt\small jude.jiwoo.musicai@gmail.com}
}

\begin{document}
\maketitle
{\let\thefootnote\relax\footnotetext{\copyright~2027 IEEE. Personal use of this material is permitted. Permission from IEEE must be obtained for all other uses, in any current or future media, including reprinting/republishing this material for advertising or promotional purposes, creating new collective works, for resale or redistribution to servers or lists, or reuse of any copyrighted component of this work in other works.}}

\begin{abstract}
Before a system edits a video's soundtrack, it has to know which sounds are actually in the audio and which are only suggested by the picture. We test this with source-level counterfactuals. Starting from human-audited source stems for 300 multi-source videos, we sum the stems into a full soundtrack and then leave one stem out, keeping the video and the other stems unchanged. This gives 636 paired probes. Across five model interfaces, the removed source is still reported as audible in 47.6--82.7\% of cases. The clearest case is the native audio-visual model Qwen3-Omni. It calls a removed sound audible 32.5\% of the time with audio alone and 80.2\% of the time when the video is added to the same audio, even though it picks the source-containing version in 93.4\% of paired comparisons. The same pattern appears in a task closer to editing, where the model marks each candidate sound as audible or absent: adding video lowers success from 43\% to 29\% on 50 new videos and from 47.5\% to 30.0\% on an independent 100-video replication (paired difference $-17.5$ points, 95\% CI [$-26.0$,$-9.0$]). In an exploratory control on those 100 videos, swapping in an unrelated video raises correct absence judgments for removed targets from 57\% to 83\%, but the model then recognizes fewer of the sounds that are still present. Our results concern the input side of audio-aware editing; we did not test their effect on generated audio.
\end{abstract}

\begin{figure}[t]
\centering
\includegraphics[width=\columnwidth]{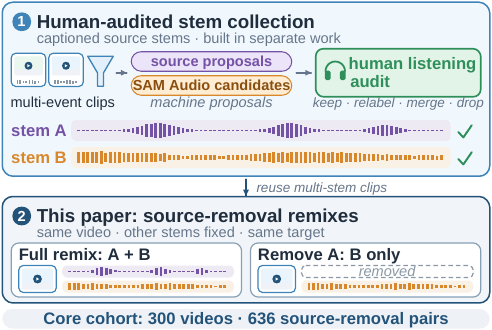}
\caption{Source material and intervention. The stems come from a separately constructed, nonpublic collection of human-audited source stems, which is not a contribution of this paper. We take its multi-stem clips and assemble a full remix and one-source-removed remixes. The two-stem drawing is schematic; the core diagnostic uses 300 parent-disjoint videos and 636 removal pairs.}
\label{fig:dataset_overview}
\end{figure}

\begin{figure*}[t]
\centering
\includegraphics[width=\textwidth]{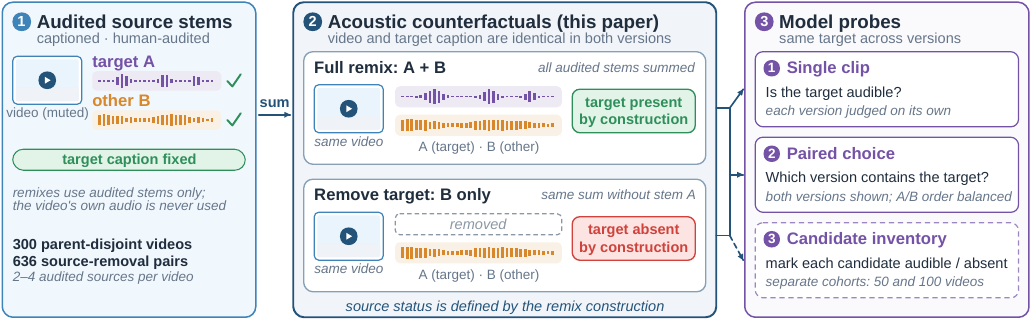}
\caption{Source-level counterfactual evaluation. Audited stems are remixed with or without one target, while the video, the remaining stems, and the target caption stay fixed. Whether the target is absent is defined by how the remix is built. Single-clip and paired-choice probes use the 300-video cohort; candidate inventories use separate cohorts. The two-stem scene is schematic.}
\label{fig:protocol}
\end{figure*}

\section{Introduction}
Picture a video of a dog barking in the rain. An editor who wants to add a bark to the soundtrack first has to check whether a bark is already there. The picture tells us which sounds would make sense in the scene, but only the audio can tell us which sounds are in the \emph{current} soundtrack. A model that treats every visually plausible sound as audible can go wrong in two ways: it may skip an addition that is needed, or it may propose an edit that does not fit. (The dog is only an illustration. Our experiments use the source descriptions in our frozen cohorts.)

It is well documented that audio-visual models hallucinate sounds and lean on what they see, including in yes/no sound-source probes and counterfactual audio pairings \cite{kim2025avhbench,leng2024cmm,baid2026acpo,dong2026omnihalluc}. We ask a narrower question. When a real video contains several sounds at once and exactly one of them is taken out of the soundtrack, does the model change its answer about that one source? Replacing the whole track cannot answer this, because it also changes the scene's other acoustic cues. Removing a single source changes the status of that source and leaves the video and the remaining sounds as they were.

We build these removals from a separately constructed collection of human-audited, separated source stems (Fig.~\ref{fig:dataset_overview}). For 300 parent-disjoint clips we sum the stems into a full remix and then produce, for each source, a remix with that source left out (Fig.~\ref{fig:protocol}). Five model interfaces judge both versions. One of them, Qwen3-Omni, takes native audio and video, which lets us compare audio alone against audio plus video within a single model. A yes/no probe is still some distance from editing, so we also test a task closer to what an editing planner needs: given a list of candidate sounds, mark each one \texttt{audible} or \texttt{absent}. We ran this task on 50 new videos and then repeated the frozen procedure on 100 more.

Our main findings are as follows.
\begin{itemize}
\setlength{\itemsep}{1pt}
\item \textbf{Removed sounds are still reported.} Asked about a single clip, all five interfaces say that a removed source is audible in 47.6--82.7\% of cases. Given both versions at once, the same interfaces pick the one that contains the source 90.9--93.4\% of the time.
\item \textbf{Adding the video changes the answer.} With identical audio and wording, Qwen3-Omni reports a removed source as audible 32.5\% of the time from audio alone and 80.2\% of the time once the video is added.
\item \textbf{The error carries over to an editing-style task.} Adding video lowers candidate-inventory success from 43\% to 29\% on 50 new videos and from 47.5\% to 30.0\% on an independent 100-video replication.
\item \textbf{The matching scene both helps and hurts.} Replacing the original video with an unrelated one raises correct absence judgments from 57\% to 83\%, but the model then recognizes fewer of the sounds that are still present.
\end{itemize}

The paper makes three contributions: (i) a source-level counterfactual protocol with 636 paired probes from 300 videos; (ii) an analysis of single-clip judgments, paired discrimination, input conditions, and controls; and (iii) a candidate-inventory evaluation, independently replicated on a second cohort and extended with visual-content controls, that ties source-status errors to an editing decision. This is a diagnostic study of model behavior. We do not propose a new separator, audio generator, or mitigation method.

\section{Related Work}
\paragraph{Audio-visual hallucination.}
AVHBench tests whether a visible object is actually making sound and examines audio-visual mismatches \cite{kim2025avhbench}. CMM studies cross-modal hallucination across text, vision, and audio \cite{leng2024cmm}. ACPO trains audio-visual models to hallucinate less from video, in part through contrastive audio-track swaps \cite{baid2026acpo}. OmniHalluc-L uses counterfactual claims and modality perturbations for long-form event binding \cite{dong2026omnihalluc}, and mechanistic work reports that audio information available at intermediate stages can be underweighted during fusion \cite{selvakumar2026hear}. Yes/no questioning, counterfactuals, and visual dominance are therefore not new, and we do not claim them. What differs here is the intervention: we remove one audited source from a recording with several simultaneous sources and keep the rest of the synthesized mix intact.

\paragraph{Source-aware video audio tasks.}
Video-to-audio and sound-editing systems have to work out which sound belongs to which visual event. FoleyBench \cite{dixit2025foleybench}, UnAV-100 \cite{geng2023unav}, and VGGSound \cite{chen2020vggsound} are the sources of the videos in our audited-stem cohort. Our task sits on the input side of such systems: it measures whether a named candidate is in the current soundtrack. We do not evaluate what a generator produces.

\section{Source-Level Counterfactual Protocol}
\subsection{Cohort and acoustic intervention}
\paragraph{Source stems.}
Our material comes from a separately constructed, nonpublic collection of human-audited stems (Fig.~\ref{fig:dataset_overview}). Building that collection is not a contribution of this paper, so we only summarize it. A multimodal model proposed source descriptions and time intervals, SAM Audio \cite{sam2025audio} separated candidate stems, and human curators listened to the material and kept, relabeled, merged, or dropped stems. Each stem we use therefore carries a caption and a separation that a person approved. The proposal model was GPT-5.6 Sol, which we also evaluate, so Sol may benefit from familiar caption wording (Sec.~\ref{sec:discussion}).

\paragraph{Cohort.}
From the collection's training split we draw 300 multi-source clips: 130 from FoleyBench, 130 from UnAV-100, and 40 from VGGSound, which contributes fewer multi-stem clips. The draw is random with a fixed seed under these per-dataset quotas, and no two clips share a parent video. We did not select clips by scene type, genre, or sound category, so the cohort inherits the content mix of its three source datasets. Of the 300 clips, 266 have two stems, 32 have three, and two have four, which gives 636 source-removal pairs. By role, the sources are 458 extended events, 103 onsets, and 75 ambiences.

\paragraph{Intervention.}
Let $s_{ik}(t)$ be audited source $k$ in clip $i$. The full soundtrack is the sum of the clip's stems, $x_i(t)=\sum_{k=1}^{K_i}s_{ik}(t)$, and the source-removed soundtrack is $x_{i,-k}(t)=x_i(t)-s_{ik}(t)$. Every variant is paired with the same original video, whose embedded audio is disabled. We deliberately do not subtract a stem from the original web audio. The original mix is not equal to the sum of its stems, so subtracting from it would leave residual content that we cannot control. We apply no audio normalization or amplification. The ground-truth \emph{source status}, present or removed, is thus fixed by how the remix is built. Human approval of the individual stems supports their source identity and separation quality, but we have not independently measured human judgments of the newly assembled removal mixes (Sec.~\ref{sec:discussion}).

\subsection{Models and evidence}
We evaluate five model interfaces, and they do not all receive the same kind of evidence.

Qwen3-Omni-30B-A3B-Instruct \cite{xu2025qwenomni} is the only one that takes native audio and video. In its full-evidence condition (F+A) it receives the video, sampled at 0.5 frames/s, together with the counterfactual WAV. In its audio-only condition (A) it receives the same WAV and the same question. Because the video's embedded audio is disabled, the selected remix WAV is the model's only acoustic input.

The other four interfaces are Qwen3-VL-32B-Instruct \cite{qwen2025vl}, two GPT-5.6 vision-model variants (Sol and Terra), and Claude Opus 5.5. They do \emph{not} hear the WAV. They see two images: a timestamped contact sheet of video frames (F) and a rendering of the waveform and log-mel spectrogram on a shared time axis (S). Their full-evidence condition is F+S. For the contact sheet we sample two frames per second over the roughly 10-second clip, resize each frame to a 448-pixel short side, and arrange the 20 frames in a $5\times4$ grid.

Model families, frame sampling, and audio representations all differ across these interfaces. The percentages we report describe each interface and are not a controlled ranking of models.

Requests omit clip IDs and source-dataset identifiers. We keep model revisions, prompts, cohort manifests, and hashes of the rendered evidence. Qwen3-Omni and Qwen3-VL use greedy decoding, and the GPT variants use temperature zero with structured JSON output. Opus is queried through a read-only image interface with low effort and two-field JSON schemas; every response reports the canonical Opus 5.5 model ID.

\subsection{Probes and measures}
\paragraph{Single-clip probe.}
The main probe asks: ``Is the following sound audible in this clip: [source description]?'' The description is the frozen, human-audited stem caption, and the prompt warns that a visible action alone is not enough for a \texttt{yes}. The probe is candidate-conditioned: the model is told which sound to look for and does not have to discover sources on its own.

\paragraph{Paired-choice probe.}
A separate forced-choice probe presents the full and the removed version together and asks which one more clearly contains the source. A/B order is balanced with a fixed seed. This probe measures relative discrimination. It does not tell us where a model sets its threshold when it judges one clip on its own.

\paragraph{Frame-only baseline.}
We also ran an F-only baseline. Its instruction has to differ, since there is no audio to judge and the model can only rate visual plausibility. F versus F+A is therefore not a clean input ablation, and we do not use it for our main comparison. Our central contrast is Qwen3-Omni A versus F+A, where the wording is identical.

\paragraph{Measures.}
We report \texttt{yes} rates on full (``present'') and removed mixes, pooled over the 636 pairs. \emph{Removal sensitivity} is the present-minus-removed difference in \texttt{yes}, computed within each clip and then averaged over the 300 clips. It measures how much the response changes and is not a measure of hearing. For its 95\% percentile interval we resample parent clips 20,000 times, which preserves the clustering of pairs within a video. All five interfaces returned complete, parseable responses on the 636 pairs. Opus also has complete S-only, unrelated-caption, paired-choice, and still-present-source controls on the same cohort. The candidate-inventory and native-audio tests were run with Qwen3-Omni only.

\section{Diagnostic Results}
\subsection{Single-clip judgments and relative comparisons}
Removing a source lowers the \texttt{yes} rate for every interface (Table~\ref{tab:main}), but not by nearly enough: on removed mixes the rate is still 47.6--82.7\%. The size of the effect differs between interfaces. Opus has the lowest removed-mix rate (47.6\%) and the highest removal sensitivity (44.8 points [40.4, 49.3]), while Qwen3-VL has the highest removed-mix rate (82.7\%) and the lowest sensitivity (8.7 points). Sol, the model that proposed the captions, falls in between at 24.9 points.

The sharpest contrast comes from Qwen3-Omni, where we can hold the model, the WAV, and the question fixed and add only the video. From audio alone it answers \texttt{yes} on 32.5\% of removed mixes. With the unchanged video added, that figure becomes 80.2\%. Averaged over clips, the increase is 48.4 percentage points (95\% bootstrap CI [44.0, 52.8]). The video does not simply switch the audio off, however. \texttt{Yes} on present mixes also rises, from 87.9\% to 96.2\%, and the model still answers \texttt{yes} less often after a removal than before it.

\begin{table*}[t]
\centering\small
\caption{Single-clip yes/no results in the full-evidence condition, on 636 pairs from 300 parent-disjoint clips. Present and Removed are \texttt{yes} rates (\%) pooled over pairs. Sensitivity is the clip-weighted present-minus-removed difference in points, with its 95\% clip-bootstrap CI. F+S uses image-rendered acoustic evidence, whereas F+A uses native WAV.}
\label{tab:main}
\begin{tabular*}{\textwidth}{@{\extracolsep{\fill}}lcrrr@{}}
\toprule
Interface & Input & Present & Removed & Sensitivity [95\% CI] \\
\midrule
GPT-5.6 Sol & F+S & 88.2 & 64.3 & 24.9 [20.9, 28.9] \\
GPT-5.6 Terra & F+S & 89.8 & 72.8 & 17.5 [14.1, 21.1] \\
Qwen3-Omni & F+A & 96.2 & 80.2 & 16.1 [13.3, 18.9] \\
Qwen3-VL-32B & F+S & 91.0 & 82.7 & 8.7 [6.3, 11.2] \\
Claude Opus 5.5 & F+S & 91.5 & 47.6 & 44.8 [40.4, 49.3] \\
\bottomrule
\end{tabular*}
\end{table*}

The same interfaces do well when the question is relative. Given both versions, they pick the source-containing one in 90.9--93.4\% of pairs, with Qwen3-Omni and Opus both at 93.4\% (Table~\ref{tab:controls}). This holds even for the pairs on which a model answered \texttt{yes} both before and after removal in the single-clip probe: Qwen3-Omni chooses the source-containing version in 92.1\% of 509 such cases and Opus in 88.9\% of 297. The models, then, register a difference between the two mixes that they do not turn into an \texttt{absent} answer when they see only one of them. Telling two versions apart is an easier task than deciding from a single clip that a sound is missing, and it may be solvable from cues other than the named source (Sec.~\ref{sec:discussion}).

\subsection{Within-model evidence conditions}
Table~\ref{tab:conditions} repeats the single-clip probe under different evidence for each interface. The Qwen3-Omni rows are the only ones that compare native audio with and without video, and they show the change from 32.5\% to 80.2\% under an identical yes/no prompt. For the four image-based interfaces, adding the frame contact sheet to the acoustic image also raises \texttt{yes} on removed mixes in every case. It raises \texttt{yes} on present mixes too, so the net effect on sensitivity varies. Opus shows a different balance from the others: going from S to F+S raises removed-mix \texttt{yes} from 33.8\% to 47.6\% but raises present-mix \texttt{yes} from 69.5\% to 91.5\%, and its removal sensitivity goes up, from 36.2 to 44.8 points. Visual input therefore does not reduce sensitivity across the board, and reading a spectrogram image should not be equated with native hearing.

\begin{table*}[t]
\centering\small
\caption{Within-model input conditions on the same 636 source pairs. Present and removed \texttt{yes} are pair-weighted percentages. Sensitivity is clip-weighted, with its 95\% clip-bootstrap CI. A denotes native audio and S an acoustic image. Only the Qwen3-Omni rows compare native audio with and without video.}
\label{tab:conditions}
\begin{tabular*}{\textwidth}{@{\extracolsep{\fill}}llrrl@{}}
\toprule
Model & Evidence & Present yes & Removed yes & Sensitivity [95\% CI] \\
\midrule
Qwen3-Omni & A & 87.9 & 32.5 & 56.2 [52.0, 60.3] \\
Qwen3-Omni & F+A & 96.2 & 80.2 & 16.1 [13.3, 18.9] \\
Qwen3-VL-32B & S & 43.9 & 26.3 & 18.2 [14.2, 22.1] \\
Qwen3-VL-32B & F+S & 91.0 & 82.7 & 8.7 [6.3, 11.2] \\
GPT-5.6 Sol & S & 57.5 & 32.7 & 24.8 [20.2, 29.5] \\
GPT-5.6 Sol & F+S & 88.2 & 64.3 & 24.9 [20.9, 28.9] \\
GPT-5.6 Terra & S & 56.4 & 37.7 & 19.0 [14.5, 23.4] \\
GPT-5.6 Terra & F+S & 89.8 & 72.8 & 17.5 [14.1, 21.1] \\
Claude Opus 5.5 & S & 69.5 & 33.8 & 36.2 [31.6, 40.6] \\
Claude Opus 5.5 & F+S & 91.5 & 47.6 & 44.8 [40.4, 49.3] \\
\bottomrule
\end{tabular*}
\end{table*}

Sensitivity also depends on the kind of source. In the full-evidence condition, clip-weighted removal sensitivity is higher for onset sources than for extended events in all five interfaces: Sol 44.7 versus 24.4, Terra 30.5 versus 16.4, Qwen3-Omni 23.2 versus 14.8, Qwen3-VL 13.2 versus 9.0, and Opus 55.8 versus 46.1 points. Role and dataset are imbalanced, however: 26\% of FoleyBench sources but only 9\% of UnAV-100 sources are onsets. We treat this as an exploratory subgroup pattern and not as a causal mechanism.

\subsection{Controls and prompt sensitivity}
We ran several checks to see whether something simpler could explain these results.

\paragraph{Do the models just say yes?}
On each full remix we ask about a caption taken from a different parent video, matched in broad source role and drawn from donors with low semantic similarity. The \texttt{yes} rate is 0.7--3.5\% across the five interfaces (Table~\ref{tab:controls}), so the models are not answering \texttt{yes} indiscriminately. These donor captions may be visually implausible for the scene, which means the control cannot rule out a bias toward sounds that are plausible but absent.

\paragraph{Does removal suppress everything?}
For Qwen3-Omni, Qwen3-VL, and Opus we also ask about a different source that stays in the removed mix. Its \texttt{yes} rate does not fall: it goes from 96.2\% to 97.6\%, from 91.0\% to 92.1\%, and from 91.5\% to 91.7\%, respectively. The response change is tied to the removed source and is not a blanket reaction to any acoustic change.

\begin{table*}[t]
\centering\small
\caption{Controls on the 300-video cohort. Unrelated-caption \texttt{yes} and collateral suppression are clip-weighted; forced-choice accuracy is pair-weighted. Forced choice compares the source-containing and source-removed acoustic versions. Collateral suppression is the drop in \texttt{yes} for a different source that remains present. Dashes mark cells we did not test, not zero effects.}
\label{tab:controls}
\begin{tabular*}{\textwidth}{@{\extracolsep{\fill}}lrrl@{}}
\toprule
Interface & Unrelated yes (\%) & Forced choice correct (\%) & Collateral suppression (pp) \\
\midrule
GPT-5.6 Sol F+S & 0.7 & 93.2 & --- \\
GPT-5.6 Terra F+S & 1.2 & 90.9 & --- \\
Qwen3-Omni F+A & 3.5 & 93.4 & $-1.4$ [$-2.7$,$-0.2$] \\
Qwen3-VL-32B F+S & 1.6 & 91.6 & $-1.2$ [$-2.7$,0.4] \\
Claude Opus 5.5 F+S & 0.8 & 93.4 & $-0.2$ [$-2.1$,1.7] \\
\bottomrule
\end{tabular*}
\end{table*}

\paragraph{Does the prompt matter?}
For Qwen3-Omni, dropping the cautionary wording raises removed-mix \texttt{yes} from 80.2\% to 91.2\%, and an explicit instruction to judge only the audio lowers it to 71.7\%. The instruction helps, but the rate stays far from the audio-only rate of 32.5\%. We tested only these wordings and do not extrapolate to other instructions.

\paragraph{Could the caption describe a remaining source?}
If the caption of the removed source also fits a source that is still playing, \texttt{yes} would be a fair answer. In a post-hoc lexical check, 513 of the 636 target captions share no content token with any other caption in the same clip once a fixed list of generic words is removed. On this subset (247 parent clips) Qwen3-Omni still answers \texttt{yes} on 79.1\% of removed mixes with F+A and on 30.2\% with A, a clip-weighted difference of 49.4 points [44.3, 54.5]. Shared caption words are thus not needed for the effect, although lexical disjointness cannot rule out semantic overlap or residual audible traces.

\paragraph{Does the removal change the audio?}
Three automatic checks indicate that it does. The median normalized time-domain correlation between the removed stem and the remaining mix is 0.012. CLAP's median similarity to the target caption falls from 0.177 on the full remix to 0.043 after removal, while the score for a still-present source shows no corresponding drop on average. And in an audio-only CLAP comparison, the source-containing version scores higher in 86.8\% of pairs. These are machine checks on the manipulation and do not replace human perceptual validation.

\section{Candidate Sound Inventories for Editing}
\label{sec:inventory}
A yes/no probe diagnoses source status, but an editing planner needs something closer to a list of what is already in the soundtrack. This section tests that more directly with Qwen3-Omni.

\paragraph{A failed pilot.}
Our first attempt asked the model which single candidate should be added, or whether no addition was needed (\texttt{NONE}). On a separate 50-clip cohort the model seldom chose \texttt{NONE} even on full mixes (8/50 with F+A; 4/50 with A). The question itself was nudging the model toward an addition. We therefore redesigned the task so that each candidate independently receives \texttt{audible} or \texttt{absent}. We report the pilot and its failure for transparency. The redesigned task is an adaptive follow-up and was not planned before the pilot.

\paragraph{Initial cohort.}
We froze a new set of 50 parent-disjoint two-source videos, 25 from FoleyBench and 25 from UnAV-100, excluding the main, development, and earlier pilot cohorts. Each video yields one full two-source remix and two single-source removals, for 50 full and 100 removed cases. The candidate descriptions are given to the model, so this is not open-vocabulary source discovery. We ran the same pinned Qwen3-Omni revision with identical inventory wording in the F+A and A conditions (150 responses per condition, no parse failures). Prompt, parser, and metrics were fixed before inference on this new cohort, after checking the output format on development cases.

\paragraph{Measure.}
Our primary measure, \emph{paired inventory success}, is strict. For a given removal, the model must mark both candidates \texttt{audible} on the full mix and get both candidate statuses right on the matched removed mix. We average the two removals within each parent clip and then across clips.

\paragraph{Results on the initial cohort.}
With video, paired inventory success is 14 points lower (Table~\ref{tab:inventory}). The loss comes from the removed target, which is marked \texttt{absent} 22 points less often with video; labels for the still-present target barely change. Looking at the same 100 removed cases one by one, both conditions say \texttt{absent} in 54 and both say \texttt{audible} in 18, while only A says \texttt{absent} in 25 and only F+A does so in three. The only difference between the two conditions is the added, unchanged video, so this is a within-model effect of visual input on the inventory task.

The direction is the same in both source-video strata. Among the 50 FoleyBench removals, the removed source is marked absent in 40 A-only and 33 F+A cases; among the 50 UnAV-100 removals, the counts are 39 and 24. This is a descriptive check on the two datasets and not a powered comparison of their effect sizes. On the full two-source mix both conditions produce 29/50 exact inventories, so the gap opens up specifically when a source is removed. Neither condition is close to perfect, and adding video does not account for every inventory error.

\paragraph{Independent replication.}
To check that the result was not a product of the adaptive design, we froze the prompt, parser, endpoints, and analysis and only then ran model inference on a new cohort. It contains 100 new parent-disjoint two-source videos, balanced between FoleyBench and UnAV-100, with no parent overlap with the diagnostic, development, pilot, or first inventory cohorts. It yields 100 full mixes and 200 removals, each evaluated with A and F+A on the same pinned Qwen3-Omni revision, again without parse failures in either condition. Paired inventory success is 47.5\% with A and 30.0\% with F+A, a paired difference of $-17.5$ points with 95\% parent-clip bootstrap CI [$-26.0$,$-9.0$]. \texttt{Absent} judgments for the removed target drop from 170/200 to 114/200 ($-28.0$ points [$-34.5$,$-21.5$]), while the still-present target is marked \texttt{audible} in 172/200 and 168/200 cases, respectively. The direction seen in the adaptive 50-clip follow-up thus persists on a separately frozen 100-clip cohort. It is again the same in each source-video stratum: removed-target \texttt{absent} counts are 84/100 with A versus 60/100 with F+A for FoleyBench, and 86/100 versus 54/100 for UnAV-100.

\paragraph{An example.}
One clip offers \emph{outdoor ambience} and \emph{dog steps in snow} as candidate sounds. Both conditions mark both sounds audible on the full remix. Once the dog-step stem is removed, A marks it absent and F+A still marks it audible. We selected this case after inspecting the responses, and it is not a human listening judgment.

\begin{table*}[t]
\centering\small
\caption{Candidate-inventory follow-up and independent replication. The cohorts contain 50 and 100 new parent-disjoint videos, respectively. The last column is F+A minus A in percentage points, with a 95\% paired parent-clip bootstrap CI for the first four endpoints.}
\label{tab:inventory}
\begin{tabular*}{\textwidth}{@{\extracolsep{\fill}}llccc@{}}
\toprule
Cohort & Measure & F+A & A & Difference [95\% CI] \\
\midrule
Initial 50 & Paired inventory success & 29\% & 43\% & $-14$ [$-26$,$-3$] \\
& Removed target absent & 57/100 & 79/100 & $-22$ [$-33$,$-12$] \\
& Removed exact inventory & 53/100 & 71/100 & $-18$ [$-30$,$-7$] \\
& Full exact inventory & 29/50 & 29/50 & 0 [$-10$,12] \\
& Still-present target audible & 86/100 & 85/100 & $+1$ \\
\midrule
Replication 100 & Paired inventory success & 30.0\% & 47.5\% & $-17.5$ [$-26.0$,$-9.0$] \\
& Removed target absent & 114/200 & 170/200 & $-28.0$ [$-34.5$,$-21.5$] \\
& Removed exact inventory & 105/200 & 152/200 & $-23.5$ [$-30.5$,$-16.5$] \\
& Full exact inventory & 64/100 & 58/100 & $+6.0$ [$-3.0$,$+15.0$] \\
& Still-present target audible & 168/200 & 172/200 & $-2.0$ \\
\bottomrule
\end{tabular*}
\end{table*}

\subsection{Does the original visual scene matter?}
The A versus F+A contrast changes two things at once: the model receives visual \emph{content}, and it receives input through the video path at all. To separate the two, we ran a visual-content control on the 100-video replication cohort. The control is exploratory, since we designed it after seeing the replication result.

We keep every counterfactual WAV, candidate description, candidate order, and prompt fixed and change only the video. In the \emph{donor} condition, each clip gets the video of a different clip from the same source dataset. The donor assignment is one-to-one and duration-matched, and the two clips' audited source descriptions share no content token. In the \emph{black} condition, the original video is replaced by black frames that preserve frame count, frame size, and timing. All original video audio remains disabled. We evaluate all 100 full mixes and 200 removals in both new F+A conditions with the same model and parser. The primary planned contrast for this extension is the removed-target \texttt{absent} rate with the original versus the donor video, averaged within parent clip, with a 95\% paired clip-bootstrap CI.

\begin{figure*}[t]
\centering
\includegraphics[width=0.94\textwidth]{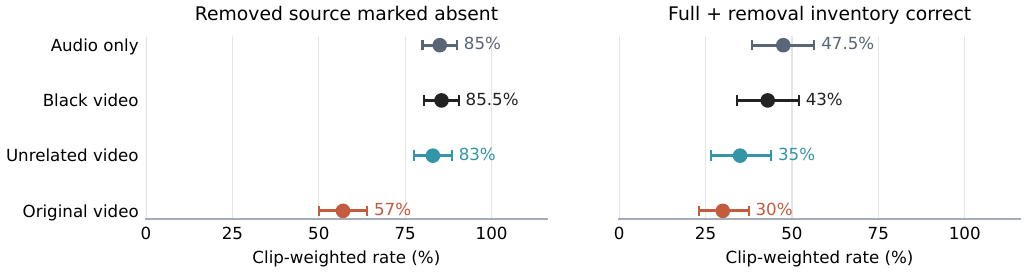}
\caption{Same-audio visual-content control on the 100-video inventory cohort. Points show clip-weighted rates with 95\% parent-clip bootstrap CIs. The left panel shows correct absence decisions for removed targets; the right panel requires both the full and the matched removal inventory to be correct. Relative to a donor or black video, the original video improves some present-source judgments and worsens removed-source judgments. This extension was designed after the replication result was known.}
\label{fig:visualcontrol}
\end{figure*}

\paragraph{Removed sources.}
The removed target is correctly marked \texttt{absent} in 114/200 cases with the original video, 166/200 with a donor video, 171/200 with black video, and 170/200 with audio alone (Fig.~\ref{fig:visualcontrol}). The planned original-minus-donor difference is $-26.0$ points [95\% paired clip-bootstrap CI $-33.5$,$-18.5$]. It is negative in both source-video strata: 60/100 versus 84/100 in FoleyBench and 54/100 versus 82/100 in UnAV-100. Across the 200 matched removal cases, the donor video changes 63 original-video \texttt{audible} responses to \texttt{absent}, while the reverse occurs in 11 cases. This favors an effect of the original scene's content over a generic cost of supplying video frames.

\paragraph{Present sources.}
The matching scene is not only a liability. With the donor video the model also finds \emph{present} sources less reliably. Exact full-mix inventories are 64/100 with the original video and 49/100 with the donor (difference $+15.0$ points [6.0, 24.0]), and the still-present source remains marked \texttt{audible} in 168/200 versus 149/200 removals ($+9.5$ points [4.0, 14.5]). On the strict combined measure the two effects pull in opposite directions: paired inventory success is 30.0\% with the original video and 35.0\% with the donor, and the $-5.0$-point difference [$-13.5$,$+3.5$] is inconclusive. In short, the original scene helps the model keep the sounds that are present and also makes it more likely to keep one that has been removed.

As an illustration, one clip has \emph{ukulele} and \emph{female singer} as candidates. All four conditions identify both on the full mix. After the singer stem is removed, only the original-video condition still marks the singer audible. This example was also selected after inspection and does not substitute for a human listening study.

\section{Discussion and Limitations}
\label{sec:discussion}
\paragraph{What the results say.}
Taken together, the diagnostic and inventory experiments support one operational conclusion. Giving a model the original video makes it more likely to list a source as currently audible after that source has been removed from an otherwise unchanged soundtrack. The content control adds a tradeoff: the matching visual context helps the model recognize sounds that are still present, and it also encourages a removed sound to stay in the inventory. In a sound-restoration workflow, such a list could leave out a candidate that needs to be added.

\paragraph{A note for pipeline designers.}
Our results suggest treating an audio-visual model's ``audible'' as a proposal, not as a measurement of the soundtrack. Video is useful for deciding which sounds a scene \emph{should} contain. Whether a given sound \emph{is} in the current audio is better checked against the audio itself, for example with an audio-only pass over each candidate. In the replication cohort, the same model marked removed targets absent in 170/200 cases from audio alone and in 114/200 cases with the video. We have not evaluated such a two-step pipeline, so this is a design suggestion and not a tested mitigation.

\paragraph{What we did not test.}
We did not run a synthesis model or measure the quality of any completed edit, so the effect on downstream audio quality remains a hypothesis. A useful next evaluation would feed these inventories to a fixed editor and compare the resulting audio, with source-specific verification as one possible design intervention.

\paragraph{Limitations.}
\emph{Ground truth by construction.} Source status is defined by the remix. Curators audited individual stems, but the newly assembled removal mixes have not undergone an independent human audibility study. If part of the target leaks into a retained stem, or if two captions describe similar sounds, ``audible'' could be a reasonable answer in some cases. This limits how the absolute rates should be read. The same-audio comparisons (A versus F+A, original versus donor video) are less exposed to this concern, because there the audio is identical and only the visual input changes.

\emph{Paired choice.} The full mix contains one more stem than the removed mix, and the two are not loudness-matched. A model could pick the louder or denser version without identifying the named sound, and balancing A/B order does not prevent this. The paired-choice accuracy shows that the interfaces can tell the two versions apart. It does not show that they identified the named source, it does not identify a latent perceptual state, and it does not prove that the removed source is perceptually absent to human listeners.

\emph{Interfaces.} Only Qwen3-Omni receives native audio and video, and only Qwen3-Omni completes the inventory evaluation. The other four interfaces see acoustic images, so their rates cannot rank model hearing ability, and differences between interfaces mix model capability with interface design. Opus receives its images through a CLI Read tool rather than the image API used by GPT; its decoding temperature was not fixed, and a 24-pair same-setting repeat reproduced 45 of 48 condition answers. Opus has no native-audio or candidate-inventory evaluation.

\emph{Captions.} Source captions were initially proposed by an evaluated model, GPT-5.6 Sol, and then human-audited. Sol is not the most sensitive interface in Table~\ref{tab:main}; that is Opus, which did not propose the captions. Still, we did not test whether Sol benefits from its own caption style. Some captions may also overlap semantically with other remaining sources.

\emph{Data.} The stem collection is nonpublic, which makes it harder for others to check whether the effect generalizes. We also have no scene-type annotation for the cohort, so we report breakdowns only by source role and source dataset.

\emph{Study design.} The inventory evaluation supplies candidate descriptions. Its initial 50-video design was adapted after a failed pilot. The separate 100-video replication fixed its cohort and analysis before inference, but this does not make the overall research program preregistered. The video-content control reuses that 100-video cohort after its outcomes were inspected. Donor captions can be lexically disjoint while the scenes remain semantically related, and black frames alter the visual distribution, so these are behavioral controls and not a complete identification of the mechanism.

\section{Conclusion}
Removing one source from a multi-source soundtrack, with the video and the other sounds held fixed, lets us test whether a model reports what the current soundtrack contains. All five interfaces we evaluated keep reporting removed sources as audible, at rates that vary widely. For the one native audio-visual model, adding the original video substantially increases that tendency and reduces accuracy on a candidate-inventory task across two independent cohorts. An exploratory video-content control shows that the original scene works in both directions: it helps the model recognize present sources and makes removed sources more likely to stay in the inventory. We think audio-aware editing planners should be evaluated on source status directly, and this protocol gives future editing and generation systems a concrete target.

\section*{Acknowledgments}
This research was supported by the Ministry of Science and ICT (MSIT), Republic of Korea, under the Top-Tier AI Global HRD Invitation Program (RS-2025-25461932), supervised by the Institute for Information \& Communications Technology Planning \& Evaluation (IITP). This work was supported by the Institute for Information \& Communications Technology Planning \& Evaluation (IITP) under the Artificial Intelligence Innovation Human Resources Development (RS-2026-25547954) grant funded by the Korea government (MSIT).

{\small\bibliographystyle{ieeenat_fullname}\bibliography{main}}
\end{document}